\documentclass[10pt,journal,compsoc]{IEEEtran}
\usepackage[T1]{fontenc}
\usepackage{amsmath,amssymb}
\usepackage{graphicx}
\usepackage{booktabs}
\usepackage{multirow}
\usepackage{xcolor}
\usepackage{url}
\usepackage[hidelinks]{hyperref}
\usepackage{siunitx}
\makeatletter
\expandafter\let\expandafter\uma@texttt@orig\csname texttt \endcsname
\ExplSyntaxOn
\tl_new:N \l__uma_tt_tl
\DeclareRobustCommand{\texttt}[1]{
  \tl_set:Nn \l__uma_tt_tl {#1}
  \tl_replace_all:Nnn \l__uma_tt_tl {--} {-{}-}
  \exp_args:NV \uma@texttt@orig \l__uma_tt_tl
}
\ExplSyntaxOff
\makeatother
\newcommand{\gbs}{\,GB/s}

\newif\ifarxiv
\arxivtrue
\newif\ifieeenotice
\ieeenoticetrue

\begin{document}

\title{Expert Tiering on Unified Memory:\\Running a 188\,GB Mixture-of-Experts Model on a 128\,GB GPU Workstation}

\author{Hiromu~Nishiuchi and~Tazro~Ohta%
\IEEEcompsocitemizethanks{\IEEEcompsocthanksitem H. Nishiuchi is with the Data Science Core, Chiba University,
Chiba, Japan, and with SoujouData Inc., Tokyo, Japan.\protect\\
E-mail: h-nishiuchi@umin.ac.jp\protect\\
ORCID: https://orcid.org/0000-0001-8515-2748
\IEEEcompsocthanksitem T. Ohta is with the Department of Artificial Intelligence Medicine, Graduate School of
Medicine, the Institute for Advanced Academic Research, and the Data Science Core, Chiba University, Chiba, Japan.\protect\\
E-mail: tazro.ohta@chiba-u.jp\protect\\
ORCID: https://orcid.org/0000-0003-3777-5945
\IEEEcompsocthanksitem H. Nishiuchi and T. Ohta are corresponding authors.}%
\ifarxiv\thanks{\ifieeenotice This work has been submitted to the IEEE for possible publication. Copyright may be
transferred without notice, after which this version may no longer be accessible. \fi The supplementary material cited
in the text is the ancillary file \texttt{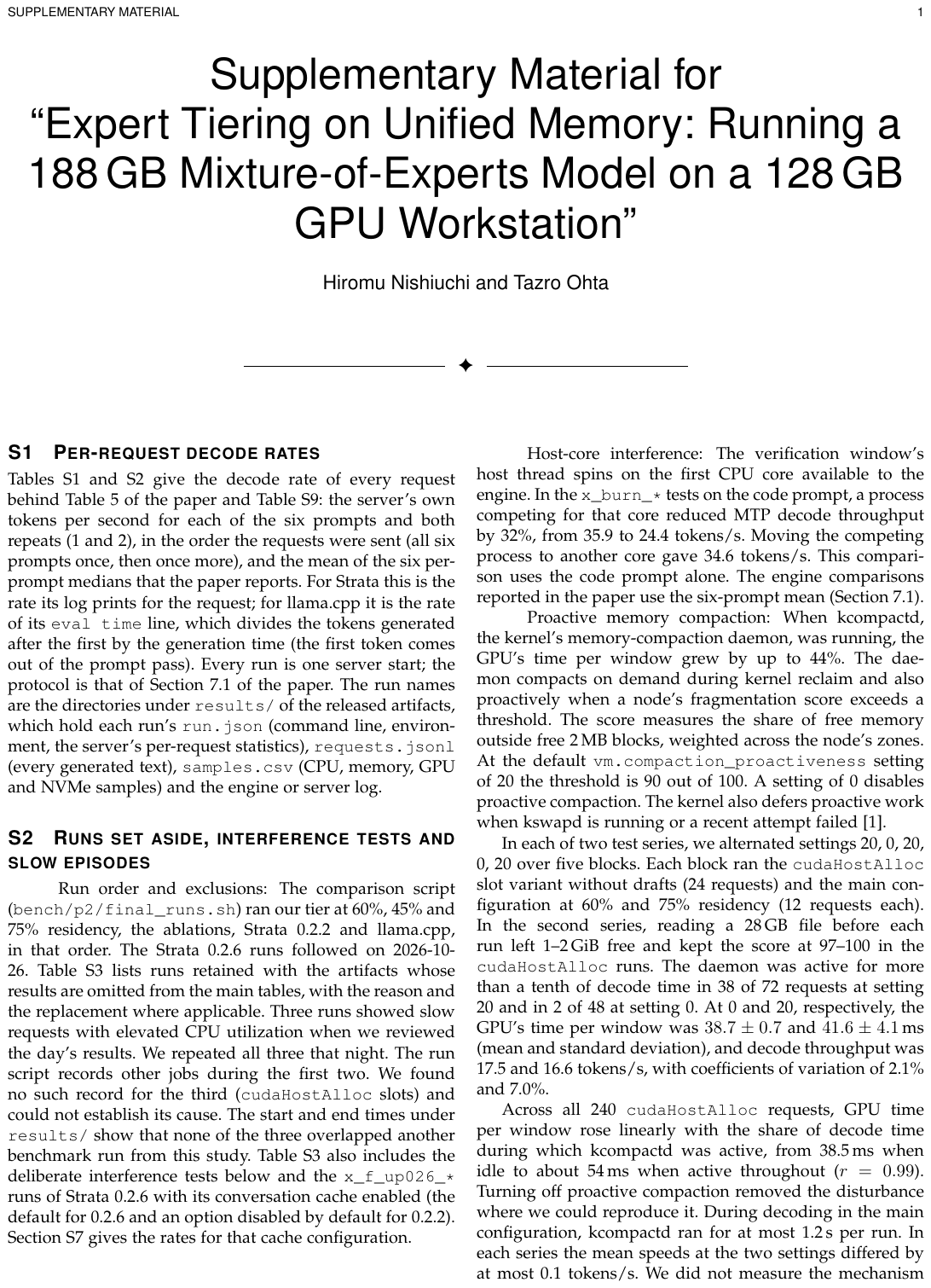} of this arXiv submission.}\fi}

\markboth{IEEE Transactions on Parallel and Distributed Systems}%
{Nishiuchi and Ohta: Expert Tiering on Unified Memory}

\IEEEtitleabstractindextext{%
\begin{abstract}
The 188\,GB 8-bit version of the Qwen3.8-Flash-Next mixture-of-experts model exceeds the 128\,GB of unified memory
on a DGX Spark. Each token uses only a fraction of the experts, but fetching them from SSD can leave the GPU idle.
The CPU and GPU share DRAM bandwidth, and a second copy of an expert displaces another. We implemented a single-copy expert tier in the Strata engine.
During decoding, each cached expert occupies one location in DRAM, and the GPU computes every routed expert.
While the GPU computes a layer's resident experts, unbuffered reads bring the missing ones directly from the SSD
into registered host slots that the GPU can read in place. Next-layer routing prediction starts reads one layer early. With 60\% of the experts resident and multi-token
prediction (MTP) drafts enabled, our tier decoded at 30.0 tokens/s and used 82\,GiB (17.6 tokens/s without drafts).
The fastest exact Strata 0.2.6 configuration we measured at comparable memory use, with unbuffered reads forced on,
reached 11.6 tokens/s with MTP and 10.2 without, and used 86\,GiB; llama.cpp computing every expert on the CPU
reached 8.8 tokens/s with its own MTP drafts and 5.2 without. Across six prompts run twice, all six tier
configurations produced the same output strings as the 45\%-resident run with drafts disabled. We also remove a limit
in Strata's verification window that sent a share of MTP's missed experts to the CPU, characterize the GB10's memory
paths, and measure the routing locality that bounds expert caches.
\end{abstract}

}

\maketitle
\IEEEdisplaynontitleabstractindextext
\IEEEpeerreviewmaketitle

\IEEEraisesectionheading{\section{Introduction}\label{sec:intro}}

\IEEEPARstart{S}{parse} mixture-of-experts (MoE) models read only a small fraction of their weights per token, so a model whose
parameters far exceed a GPU's memory can still decode at interactive speed if the experts each token routes to can be
fetched in time. Most work on expert offloading assumes a discrete GPU attached over PCIe. Popular experts can stay
in GPU memory, with the rest fetched from host memory or SSD, prefetched using predicted routing, or computed on
the CPU where their weights are stored (Section~\ref{sec:related}). The cost of crossing the PCIe link shapes this
choice.

Desk-side GPU workstations built around a unified memory pool change that trade-off. NVIDIA's DGX Spark pairs a
Blackwell GPU with 20 Arm cores, 128\,GB of shared LPDDR5X and a 4\,TB NVMe SSD. AMD's Ryzen AI Max and Apple's
M-series machines also use unified memory. On the Spark, driver-allocated GPU memory, pinned host memory and the
page cache draw from the same DRAM. Keeping two copies of an expert leaves less room for other experts, and
computing some experts on the CPU draws on the GPU's memory bandwidth. How can an engine keep as many distinct
experts as possible in a form the GPU can read directly, and bring the rest from NVMe without stalling the GPU?

We study this question with the 188\,GB Q8\_0 quantization of Qwen3.8-Flash-Next. Its routed experts alone occupy
128.3\,GB, or 98\% of the memory Linux can use on the Spark. The 66\,GB Q2\_0 file fits, but has higher perplexity
on WikiText-2 (Section~\ref{sec:quality}). llama.cpp, the other engine that runs the Q8\_0 file, computes every
expert on the CPU and decodes it at 5.2 tokens/s (8.8 with MTP drafts). Our design keeps one resident DRAM copy per cached expert and computes
every routed expert on the GPU. During a verification window, when the engine checks draft tokens together, it reads
missing experts directly into registered host slots while the GPU computes the resident ones.
With 60\% of the experts resident, our tier decodes Q8\_0 at 30.0 tokens/s with multi-token prediction (MTP)
drafts, compared with 11.6 tokens/s for the fastest exact Strata 0.2.6 configuration we measured at comparable
memory use (82 and 86\,GiB, respectively).

The design and the experiments address three questions.
\begin{itemize}
\item \emph{How can the GPU use a single resident copy?} We measure the GB10's memory paths to select how the GPU
reads an expert and how the SSD fills its slot (Section~\ref{sec:char}). With all Q2\_0 experts in DRAM,
we identify a limit in Strata's verification window that sends some experts to the CPU even when the engine is
configured to send every miss to the GPU. This experiment isolates the compute path from the cost of reading
experts from the SSD (Sections~\ref{sec:p0} and~\ref{sec:eval-p0}).
\item \emph{How can computation proceed during an SSD miss?} Our tier combines unbuffered NVMe reads into
GPU-readable slots with Strata's exact, batched verification of MTP drafts on the GB10
(Sections~\ref{sec:design} and~\ref{sec:impl}). On Apple silicon, streamlx already combined overlap and next-layer
prefetch, and oMLX adopted the overlap~\cite{omlx3686,omlx4037}. We measure how much throughput the overlap adds with
prediction disabled, then how much more next-layer prefetch adds with overlap enabled (Section~\ref{sec:ablation}).
\item \emph{What sets the remaining limit?} On the 188\,GB model we measure decoding speed and SSD wait as the
resident share changes, and check whether the generated text changes across configurations
(Section~\ref{sec:eval}). Separately, we replay routing traces from this model and five others to measure how many
cache misses different replacement policies could avoid (Section~\ref{sec:locality} and the supplementary material).
\end{itemize}
Code, benchmark harness, per-run logs and routing traces are released (see ``Artifact Availability'' after the conclusion).

\section{Background and Problem Setting}
\label{sec:background}

\subsection{The model}
Qwen3.8-Flash-Next~\cite{qwen38} has 48 layers: 36 use a gated DeltaNet linear-attention mixer and 12 a sparse attention that reads
at most about 2,048 selected positions. Every layer ends in an MoE block with 512 routed experts, of which the router
picks 10 per token, and one shared expert. The residual stream is widened to four gated branches. The second layer
(\texttt{blk.1} of the GGUF) adds a per-layer embedding (PLE) looked up from a 51-billion-parameter n-gram table: 16 rows
of 160 values per token, addressed by hashes of the last two and of the last three token ids. A one-layer MTP head proposes draft tokens.

Table~\ref{tab:bytes} gives the byte budget of the two quantizations we use. The Q8\_0 file of
Unsloth~\cite{unslothq8} stores the routed experts and most other matrices in 8-bit blocks (a few small ones in F32 or
BF16); its routed experts take 128.3\,GB (5.22\,MB per expert) and its n-gram table 54.4\,GB. The
GSQ-RCO Q2\_0 file of ISTA-DASLab~\cite{gsqrco} compresses the experts to about 2.25 bits per weight (1.38\,MB per expert, 34.0\,GB
in total) and the table to 4-bit IQ4\_NL (28.8\,GB). Decoding one token reads all dense weights once and 10 experts
per layer: 4.03\,GB for Q2\_0, of which 84\% is dense, and 7.30\,GB for Q8\_0, of which 66\% is dense. Q2\_0 has 33\%
higher perplexity than Q8\_0 on wikitext-2 and agrees with Q8\_0's top-1 token 81.7\% of the time
(Section~\ref{sec:quality}), which is why a user with 128\,GB of memory would want the larger file.

\begin{table}[t]
\centering
\caption{Bytes of the two quantizations. ``Per token'' is what one decoded token reads without speculation.}
\label{tab:bytes}
\begin{tabular}{lrr}
\toprule
& Q2\_0 (GSQ-RCO) & Q8\_0 (Unsloth) \\
\midrule
File & 66.4\,GB & 188.2\,GB \\
Routed experts & 34.0\,GB & 128.3\,GB \\
\quad one expert & 1.38\,MB & 5.22\,MB \\
N-gram (PLE) table & 28.8\,GB & 54.4\,GB \\
Dense weights & 3.37\,GB & 4.79\,GB \\
Read per token & 4.03\,GB & 7.30\,GB \\
\bottomrule
\end{tabular}
\end{table}

\subsection{Speculative verification}
With MTP, the engine verifies the last accepted token and up to $T-1$ drafts in one pass over all 48 layers (a
\emph{verification window}). The dense weights are read once for all $T$ tokens, while the routed experts become the
union of the window's tokens' choices: about 5 more experts per layer for each extra token on this model. Strata's
verification is exact: every kernel computes each token's arithmetic as the single-token kernel would, so a draft is
accepted exactly when greedy decoding would have produced it.

\subsection{The machine}
The DGX Spark's GB10 combines a Blackwell GPU (compute capability 12.1) with 10 Cortex-X925 and 10 Cortex-A725 cores
and 128\,GB of LPDDR5X (273\gbs{} peak), of which Linux reports 121.7\,GiB as usable. The GPU and the CPU share the
memory controller. The GPU can address pageable host memory through the host's page tables
(\texttt{pageableMemoryAccessUsesHostPageTables}), pinned host memory through mapped device pointers, and its own
allocations; all three are the same DRAM. Storage is a 4\,TB Samsung NVMe SSD on PCIe~5.0 $\times$4.

\subsection{Problem}
The 188\,GB file does not fit, and its 128.3\,GB of experts alone would take 98\% of the usable memory. After the dense weights, the KV cache, the
MTP head, the operating system and a few GiB kept free, about 100\,GiB remain for experts, so about a sixth of the experts
must live on the SSD.
The engine must decide where each expert's bytes are read from by the GPU, how DRAM is divided between copies, and how
missed experts reach the GPU without stalling it, while keeping the output identical to the fully resident computation.

\section{Existing Designs and Their Limits on Unified Memory}
\label{sec:related}

\paragraph{Expert offloading for discrete GPUs}
Eliseev and Mazur keep recently used experts in GPU memory and prefetch the next layer's experts by applying that
layer's gate to the current hidden state~\cite{eliseev2023}. MoE-Infinity drives replacement and prefetching from
request-level activation traces~\cite{moeinfinity}. Pre-gated MoE~\cite{pregated} fine-tunes the model so that each
layer's gate selects the next layer's experts, and ProMoE~\cite{promoe} trains small per-layer predictors that look one
to two layers ahead, so their transfers start early. Later work predicts more accurately or further ahead: from a
better proxy of the next router input~\cite{specexperts}, from the same layer's pre-attention
activations~\cite{preattn}, with sequence models that forecast several layers and tokens ahead~\cite{seqmoe}, or with
a trained prerouter whose prediction replaces the routing~\cite{edge0}. Fiddler~\cite{fiddler},
KTransformers~\cite{ktransformers} and HybriMoE~\cite{hybrimoe} compute experts held in host memory on the CPU instead
of moving them over PCIe, because host DRAM is several times faster for the CPU than the link is for the GPU;
MoE-Lightning~\cite{moelightning}, aimed at batched throughput, instead runs attention on the CPU and streams paged
expert weights to the GPU. Most of these treat GPU memory and host memory as separate tiers joined by a link. On a
unified-memory GPU that link does not exist: the GPU reads host DRAM at nearly full bandwidth, so a transfer is a
wasted copy and CPU computation competes with the GPU for the same memory bandwidth (Section~\ref{sec:char}).

\paragraph{Unified memory and SSD tiers}
On Apple silicon, streamlx already overlaps computation on resident experts with SSD reads for misses and
prefetches the next layer's experts. oMLX adopted the overlap in September 2026~\cite{omlx3686,omlx4037}.
streamlx later added exact MTP acceptance using single-token forwards staggered one layer apart~\cite{streamlx4,streamlx6}.
Our GB10 design reads missed experts directly into registered slots that the GPU reads in place. It overlaps these
reads with computation inside Strata's exact MTP verification window, which verifies the drafts together in one pass.
Section~\ref{sec:ablation} measures the effects of this overlap and next-layer prefetching.

Other engines make different trade-offs when experts exceed shared DRAM. On Jetson, MoE-APEX (HOBBIT in its
preprint) loads lower-precision copies of less critical missed experts~\cite{hobbit}, and S2-MoE biases routing
toward experts favored across the verification batch~\cite{s2moe}. On Apple silicon, Edge0 streams experts by
memory mapping and lets its prerouter choose the experts~\cite{edge0}. All three can change the output to read less.
LLM in a Flash loads only FFN neurons predicted to be active~\cite{llmflash}. EdgeMoE~\cite{edgemoe},
PowerInfer-2~\cite{powerinfer2} and cache-conditional experts~\cite{cacheconditional} keep expert or FFN weights
in storage on edge boards and phones. On discrete-GPU PCs, SSD-LLaMA caches experts in VRAM and DRAM over an SSD
tier~\cite{ssdllama}, while FlashMoE caches experts in VRAM and reads misses from SSD~\cite{flashmoe}.

The choice of I/O path also depends on the machine. Si et al.\ show that on GH200 the GPU reads file-backed host
pages as fast as pinned memory~\cite{ownexpertcache} and argue for adopting file-backed pages directly~\cite{ingestiontax}.
On the GB10 the GPU likewise reads cached pages at about the rate of registered memory, but refilling those pages
from storage through faults is slower than issuing unbuffered reads (Table~\ref{tab:membw}).
Practitioner engines also stream experts from SSD on Apple silicon~\cite{flashmoe_apple,strata}. One reports that
OS read-ahead hints brought no gain and that concurrent SSD reads slowed its GPU kernels, while a deferred pipeline
that overlapped part of the I/O with computation did help~\cite{flashmoe_apple}. Section~S7 of the supplementary material gives the GH200 results and the history of the
Apple-silicon engines.

\paragraph{Engines that run this model}
llama.cpp~\cite{llamacpp} runs Qwen3.8-Flash-Next with MTP drafting; for files larger than memory it keeps experts in
the memory-mapped GGUF and computes them on the CPU (\texttt{--cpu-moe}), optionally caching some in GPU memory
(\texttt{--moe-cache-mib}). Strata~\cite{strata} is an engine written for this model family on a 12--24\,GB GPU and
64\,GB of RAM: it fills spare GPU memory with the most-routed experts, holds every expert in a resident host arena
whose pages it tries to pin, computes the missed ones on the CPU in place, sends a share of them to the GPU over PCIe,
and verifies MTP drafts exactly. Its later releases add a RAM-budget mode in which the CPU computes the experts beyond
a budget from the GGUF, read through the page cache or, when it would have no room, with unbuffered reads, while the
next layer's predicted experts are read ahead. We build on Strata 0.1.27 and compare against releases 0.2.2 and 0.2.6 of its Qwen engine. Section~S7 of the
supplementary material distinguishes these from later releases and from Strata's separate engine for DeepSeek-V4.1-Flash.

\paragraph{Speculative decoding and MoE}
Speculative decoding~\cite{leviathan} and MTP heads or modules~\cite{gloeckle,deepseekv3} verify several tokens per pass, so the
dense weights are read once per window, but every token in the window routes to its own experts. Cascade~\cite{cascade}
decides when speculation pays for an MoE target and EcoSpec~\cite{ecospec} prefers drafts whose experts the window
already loads; SP-MoE~\cite{spmoe}, Specter~\cite{specter} and DraftExpert~\cite{draftexpert} use drafts to prefetch
experts; MoE-Spec~\cite{moespec}, AcceptMoE~\cite{acceptmoe} and S2-MoE~\cite{s2moe} cap, restrict or bias the experts
used in verification, which can change the output. We keep verification exact and use
the window only as it is.

\paragraph{Unified-memory characterization}
Grace Hopper~\cite{gh200icpp,gh200ispass} couples a CPU LPDDR5X memory and a GPU HBM memory of different speeds;
MI300A~\cite{mi300a} shares one HBM3 pool between CPU and GPU, as the GB10 shares its LPDDR5X, but has been
characterized with HPC applications, not MoE inference. We are not aware of a characterization of the GB10's memory
paths for MoE inference.

\section{The GB10's Memory Paths}
\label{sec:char}

We measured what the GB10 offers an MoE engine with microbenchmarks written for this study (released with the
artifacts): GPU kernels that stream or gather 1.38\,MB expert-sized blocks from memory obtained in different ways, CPU
streaming threads, and unbuffered and memory-mapped reads from the NVMe SSD. Table~\ref{tab:membw} summarizes them.

\begin{table}[t]
\centering
\caption{GB10 memory and storage paths (microbenchmark medians, or means and whole-run throughputs where a run gives one;
GPU reads are sequential, NVMe reads random).
Host memory is pinned with \texttt{cudaMallocHost} or registered with \texttt{cudaHostRegister}.}
\label{tab:membw}
\setlength{\tabcolsep}{4pt}
\begin{tabular}{lr}
\toprule
GPU read, \texttt{cudaMalloc} & 233\gbs \\
GPU read, pinned host memory & 213--219\gbs \\
GPU read, registered host memory & 168\gbs \\
GPU read, pageable/managed/page cache & 161--165\gbs \\
Gather of 10 experts, \texttt{cudaMalloc} & 61.9\,\textmu s \\
\quad pinned / registered & 67.6 / 89.6\,\textmu s \\
CPU read, 10 X925 / all 20 cores & 92 / 102--130\gbs \\
CPU and GPU concurrently (sum) & 223--229\gbs \\
NVMe \texttt{O\_DIRECT}, 5\,MB, QD 1 / 8 & 9.1 / 12.2\gbs \\
NVMe \texttt{O\_DIRECT}, 1.7\,MB, QD 1 / 8 & 4.3 / 10.8\gbs \\
mmap faults, 1 / 8 / 32 threads & 0.67 / 2.55 / 8.32\gbs \\
\quad with \texttt{MADV\_RANDOM} & 0.02 / 0.12 / 0.48\gbs \\
Launch + sync; graph replay/kernel & 4.8; 0.45\,\textmu s \\
GPU$\rightarrow$host$\rightarrow$GPU flag round trip & 1.15\,\textmu s \\
\bottomrule
\end{tabular}
\end{table}

\paragraph{One DRAM, three speeds}
The same LPDDR5X is read by the GPU at 233\gbs{} when the driver allocated it, at 213--219\gbs{} when it is pinned
host memory from \texttt{cudaMallocHost}, and at 161--168\gbs{} when it is ordinary host memory reached through the
host's page tables, whether registered with \texttt{cudaHostRegister}, pageable, managed, or a file's page cache.
Transparent huge pages did not change the last group. For an expert-sized gather, the gap is wider: ten 1.38\,MB
experts take 61.9\,\textmu s from driver-allocated memory and 89.6\,\textmu s from registered memory. The GPU's
address translation, not the DRAM, sets the rate an engine sees.

\paragraph{CPU and GPU do not add up}
The CPU cores alone read at most 130\gbs; together with the GPU the sum stays at 223--229\gbs{}, the GPU's rate alone.
Any expert the CPU computes takes bandwidth from the GPU instead of adding to it. This is the opposite of a discrete
GPU, where host DRAM is a separate bus that the CPU can use for free while the GPU works from its own memory.

\paragraph{NVMe: unbuffered reads, not page faults}
Unbuffered (\texttt{O\_DIRECT}) reads of expert-sized blocks reach 9--12\gbs{} with a handful of requests in flight.
Page faults on a memory-mapped file are a different device: with the default readahead a single thread faults in
0.67\gbs; random-access hints switch readahead off and with it most of the rate (0.02--0.5\gbs); 32 faulting threads
reach 8--10\gbs{} only with readahead. An engine that touches a mapped expert pays page-fault latency per
4--128\,KiB and competes with the page cache's own eviction, whereas one unbuffered request per MiB moves an expert
into memory the engine controls.

\paragraph{Fine-grained host coordination is cheap}
A GPU kernel that raises a flag in mapped memory, a host thread that sees it, and a second flag the GPU spins on take
1.15\,\textmu s; a kernel replayed from a CUDA graph costs 0.45\,\textmu s. A per-layer host decision costs far less
than reading one expert.

\paragraph{Design consequences}
These measurements suggest four rules for a unified-memory MoE engine. (R1) Compute every expert on the GPU: the CPU
cannot add bandwidth. (R2) Keep exactly one copy of each cached expert, in memory the GPU can read in place; a second
copy in faster driver memory buys at most the gap between the two paths for the experts it holds. (R3) Read missed
experts with unbuffered I/O into that copy, not through page faults. (R4) Hide each layer's NVMe latency behind GPU work.

\subsection{Case study: Strata's verification window on unified memory}
\label{sec:p0}

We first tested rule R1 in Strata 0.1.27 on the 66\,GB Q2\_0 model. Its experts fit in DRAM, so we can isolate
the cost of sending a cache miss to the CPU before introducing an SSD tier. Strata decodes with MTP by default.
At each layer of a verification window, the GPU publishes the routed expert ids in mapped memory and rings a doorbell.
The GPU computes its cached experts and a configurable share of misses, which it reads from pinned host memory
(\texttt{--pcie-frac}). The CPU computes the rest, and the GPU waits for its results. On the GB10, setting
\texttt{--pcie-frac 1} should send every miss to the GPU.

It did not. With the Q2\_0 file, a 1,024-slot GPU cache and \texttt{--pcie-frac 1}, decoding without drafts ran at
29.2 tokens/s with the CPU idle, but MTP ran at 42.5 tokens/s with the CPU 98\% busy, and a window of 74.4\,ms spent
27.6\,ms with the GPU waiting for the CPU (Table~\ref{tab:p0-window}). The cause was in the window's planning: the GPU's
share of the missed experts was capped at the number of staging slots (16 per layer, 8 per token group when a window is
split), whether or not that share is staged. A single token routes at most 10 experts, so drafts-off decoding never
reached the cap; a window of 3--6 tokens routes the union of their experts, about 21--36 per layer, and everything past
the 16th went to the CPU, whose expert kernels on the Arm cores are portable rather than vectorized for this model. The
default share mode also copied each GPU-read expert into a staging slot first, a 7.1\,ms per window copy within the
same DRAM.

\begin{table}[t]
\centering
\caption{Where an MTP window's time went (Q2\_0, 1,024-slot cache, all misses requested on the GPU, code prompt,
256 tokens). Per-layer counts are distinct experts per layer and window. Table~\ref{tab:p0} gives the six-prompt results.}
\label{tab:p0-window}
\setlength{\tabcolsep}{2.5pt}
\begin{tabular}{lrrrrrr}
\toprule
& tok/s & window & GPU & CPU wait & \multicolumn{2}{c}{experts/layer} \\
& & ms & ms & ms & CPU & direct \\
\midrule
Staged (default) & 42.5 & 74.4 & 69.4 & 27.6 & 4.0 & 13.3 \\
Direct, capped & 44.3 & 69.6 & 64.6 & 29.7 & 3.9 & 13.3 \\
Direct, uncapped & 66.4 & 46.5 & 37.1 & 0.1 & 0 & 16.7 \\
All on GPU & 66.0 & 46.8 & 37.5 & 0.1 & 0 & -- \\
\bottomrule
\end{tabular}
\end{table}

The fix is three changes, about 30 lines: in the mode where the GPU reads missed experts in place, the cap is the
window's plan capacity rather than the staging slots; on an integrated GPU the defaults become ``every miss to the GPU,
read in place''; and the automatic cache size on an integrated GPU is bounded at 4,096 slots, because every cache slot
is a duplicate of an expert the GPU can already read. Section~\ref{sec:eval-p0} reports the result. The same cap is
still present in Strata 0.2.2, where it costs little speed but still costs CPU time and exact output. On the Q2\_0 file
with 4,096 or 1,024 slots and every miss read in place (three prompts, two repeats), 0.2.2 sends 0.8 or 2.4 experts
per layer and window to the CPU, keeps 58\% or 80\% of the CPU busy and gives different texts on repeated runs; with
the first change it uses 6\% of the CPU, repeats the fully cached run's texts exactly and decodes 2--5\% faster.

\section{Design}
\label{sec:design}

\subsection{Overview}
\begin{figure}[t]
\centering
\includegraphics[width=\columnwidth]{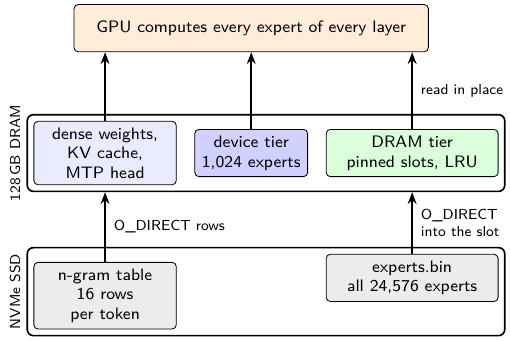}
\caption{Expert tiers on a unified-memory GPU. While decoding, each cached expert has one standing copy in DRAM (in
the device tier or in a host slot) and the GPU reads it in place; the SSD file is the backing store, and missed experts
go from it straight into a DRAM slot.}
\label{fig:design}
\end{figure}

The GPU computes every routed expert (R1, Figure~\ref{fig:design}). During decoding, each cached expert occupies one
location in shared DRAM, which the GPU reads in place (R2). The fixed \emph{device tier} holds experts in driver-allocated memory, alongside
the dense weights, KV cache and MTP head. The \emph{DRAM tier} holds experts in registered host slots that the GPU
reads through mapped device pointers. We call the fraction of all experts held in these two tiers the \emph{residency}.

The \emph{NVMe tier}, the SSD file \texttt{experts.bin}, is the backing store for all experts. Each expert occupies
a contiguous blob, page-aligned in Q8\_0.
When a layer needs a missing expert, the host reads it with \texttt{O\_DIRECT} straight into its DRAM slot (R3).
The GPU computes the layer's resident experts while these reads complete (R4). During prompt processing, staging
buffers hold an expert only for the chunk that uses it (Section~\ref{sec:design-prompt}). As in Strata, the
n-gram table stays on the SSD and the engine reads 16 rows per token with unbuffered I/O.

\subsection{One copy across the tiers}
At start-up, the engine fills the device tier with the experts most frequently selected in a routing profile.
It is kept small (1,024 slots, 5.0\,GiB for Q8\_0), because a driver-allocated copy buys only the faster read path
(233 against 168\gbs{}, Table~\ref{tab:membw}) for the experts it holds. The DRAM tier uses the rest of the expert memory budget. It is warmed from the same
profile at 12\gbs{} and admits only experts absent from the device tier.

The DRAM tier uses exact LRU replacement across all layers. In the target model's trace replay, LRU missed about
twice as often as Belady's optimal policy, which knows future accesses. LRU-2 and ARC had miss rates close to LRU's,
and counting frequencies did worse (Section~\ref{sec:locality}). We therefore kept LRU and focused on reducing the
time a miss leaves the GPU waiting.

\subsection{The verification window with an NVMe tier}
\label{sec:window}
Strata's verification window is one CUDA graph over all 48 layers. We use its two flags in mapped memory to let
the GPU compute each layer's resident experts while the SSD supplies the rest. At each layer the GPU publishes the
window's routed experts and rings a doorbell. Flag~A releases the list of resident experts for computation.
Flag~B releases the list of newly arrived experts.

When layer $\ell$ rings the doorbell, the host first touches its resident experts in LRU order. For each miss it
reserves the least recently used eligible slot, maps the expert to it and queues unbuffered reads in 1\,MiB requests
so several I/O threads can serve one expert. The host writes the two lists, including the slot addresses, and
raises flag~A. While the GPU computes the resident experts, the host waits for this layer's reads and then raises
flag~B. The GPU combines the experts' outputs in a fixed order, so their memory tier does not change the arithmetic.

\paragraph{Why eviction is safe}
The window runs on one CUDA stream. By the time layer $\ell$ rings the doorbell, the GPU has finished computing
every expert in earlier layers. The eviction scan skips slots touched by the current host call or the immediately
preceding call. This also protects slots still in use when one layer's window is split into two token groups.

\subsection{Next-layer prediction}
Waiting for a layer's misses after its routing is known leaves at most the resident experts' computation, a fraction of
a millisecond, to hide an SSD read. We therefore add next-layer prediction as in Eliseev and Mazur's
speculative expert loading~\cite{eliseev2023}: each layer also applies the next layer's router to its own router
input (one more BF16 matrix--vector product per layer, inside the window's graph) and writes the top-10 experts per token next to the routed ones. The host starts
reads for the predicted experts that are not resident right after it publishes the current layer's plan, behind the
current layer's own reads in the queue. A wrong prediction costs a read and evicts a cold slot. The prediction only schedules reads and never changes
which experts are computed, unlike Pre-gated MoE~\cite{pregated}, which fine-tunes the model so that this choice
becomes the routing. Section~\ref{sec:ablation}
measures how often the predictions are used and why a wider or deeper prediction did not pay.

\subsection{Prompt processing}
\label{sec:design-prompt}
Strata processes a prompt in chunks of up to 8,192 tokens and streams the experts each layer of a chunk routes to
through a ring of device buffers. With the NVMe tier, a chunk touches nearly every expert, so admitting them would
flush the decode working set. Experts in the device or DRAM tier are copied from their slots; the others are read
directly from \texttt{experts.bin} into the stager's pinned buffers by its threads, bypassing the DRAM tier.

\subsection{What the design does not do}
It does not change the arithmetic: there is no skipping of low-ranked experts, no lower-precision substitute and no
CPU computation, so the output is the fully resident computation's. It does not reorder the work of a window across
layers; the only cross-layer mechanism is the prediction.

\section{Implementation}
\label{sec:impl}

We implemented the design in Strata 0.1.27 (tag v0.1.27, commit 99b40973, MIT license), which we first ported to the GB10: the
CPU expert kernels are x86 intrinsics, so the port replaces them with portable code and NEON dot products and maps the
x86 pause and fence intrinsics to their Arm equivalents. The changes for this paper add 514 lines in two new files (the
tiered source and its header) and change about 440 lines in 18 others.

\paragraph{Expert file}
\texttt{tools/iq\_pack.py --experts-bin} writes \texttt{experts.bin}: per layer, 512 blobs of
[gate rows $|$ up rows $|$ down rows], the GGUF's own blocks. A Q8\_0 blob is 5,222,400 bytes, exactly 1,275 pages,
so every blob is page-aligned and is read with one unbuffered request per MiB. Q2\_0 blobs (1,382,400 bytes) start
mid-page every other expert; a slot has one page of slack and the blob pointer is offset into it. Writing the 128\,GB
file took about four minutes.

\paragraph{Tiered expert source}
\texttt{TieredExpertSource} implements Strata's \texttt{ExpertSource} interface, overriding its per-layer hook
(\texttt{begin\_layer}) and adding two methods used by the window (\texttt{loading}, \texttt{wait\_loads}) and one by
the prediction (\texttt{prefetch}).
Its slots are one \texttt{mmap}'d region registered with \texttt{cudaHostRegister}; we also tried
\texttt{cudaHostAlloc}, which the microbenchmark of Table~\ref{tab:membw} favors, but in the engine it made the expert
kernels 9\% slower and decoding no faster. Reads go through the engine's existing asynchronous file object (16 threads
issuing \texttt{pread} on an \texttt{O\_DIRECT} descriptor); the prompt path has its own descriptor for its bypass
reads. Replacement is exact LRU over an intrusive list.

\paragraph{Window}
The verification window's plan already had a second list, released by flag~B, which upstream used for the experts the
GPU computed over PCIe from pinned host memory, read in place or staged by DMA or by a copy kernel according to its
PCIe mode (its CPU share arrives through a separate flag); we fill it with the experts in flight instead, and add the GPU's prediction kernels (a BF16 matrix--vector product with the next layer's
router and a top-$k$ selection), which write to mapped memory before the layer's doorbell rings. The host thread that serves the doorbell issues the reads and waits for them; it does nothing
else, because the CPU computes no experts.

\paragraph{Q8\_0}
Strata 0.1.27 did not run Unsloth's Q8\_0 file. We added Q8\_0 to its grouped expert kernels (llama.cpp's
\texttt{vec\_dot\_q8\_0\_q8\_1}), to the dequantizer used by the token embedding and the prompt path, and to the
n-gram table reader (170-byte rows instead of IQ4\_NL's 90); the packer converts the F32 PLE convolution to the F16 the
kernel reads, and the small projections the engine reads in BF16 (1.4\,GB, hyper-connection and SSM matrices stored
as Q8\_0) are rounded to BF16. Strata's later releases had added the same support independently. A greedy decode of
the code prompt matched llama.cpp's on the same Q8\_0 weights (llama.cpp reading the six shards, our engine the
merged file and its pack) for all 128 tokens compared.

\paragraph{Baseline builds}
Strata 0.2.2 does not build for Arm Linux with CUDA. Following its own Apple-silicon build, we compiled it without its
x86 CPU kernels (stubs that abort if called; its feature probes report no AVX, so it selects ggml's NEON paths), mapped
the two intrinsics, and let its start-up check accept an Arm CPU. llama.cpp is commit 339f324 built with CUDA for
compute capability 12.1.

\section{Evaluation}
\label{sec:eval}

\subsection{Setup}
Our main experiment measures decode throughput on the 188\,GB Q8\_0 model, whose experts cannot all reside in the
DGX Spark's DRAM (Table~\ref{tab:q8}). A separate experiment uses the smaller Q2\_0 model to isolate the
verification-window fix when the experts fit in memory (Table~\ref{tab:p0}).

All experiments use one DGX Spark (GB10, 128\,GB, 4\,TB Samsung NVMe, CUDA 13.0, driver 580.126.09, Linux 6.17).
We send requests to each engine's OpenAI-compatible server at temperature 0 with thinking off. Strata uses an 8-bit
KV cache. For Table~\ref{tab:q8}, each run uses a 32K context and generates 256 tokens for each of six short prompts
(Python code, an English story, an explanation, a math solution, a Japanese essay and a Japanese technical text).
Prompt-processing tests use documents of 5.4K and 18.9K tokens, and also 25.6K for Q2\_0, with a nonce to prevent
prefix reuse. Two llama.cpp measurements used a 16K context: prompt processing (supplementary material, Section~S6)
and its side of the 128-token output comparison (Section~\ref{sec:quality}).

\paragraph{Protocol}
Each run of Table~\ref{tab:q8} starts a fresh server and sends the six prompts in the order above, then repeats the
sequence, with no warm-up request. Our engine initializes both expert tiers from Strata's routing profile
(\texttt{data/expert-profile.bin}), which Strata's authors collected on their own prompts, distinct from ours.
Later requests inherit the expert cache
state of the preceding requests. The n-gram row cache starts empty, so the first pass reads rows from the SSD and the
repeat finds them cached. With drafting enabled, Strata's default window contains the current token, up to three MTP
drafts and up to two prompt-lookup drafts, with a draft probability threshold of 0.5. Strata verifies the drafts
exactly. llama.cpp uses up to three MTP drafts with no prompt lookup, and its MTP output differed from its own
drafts-off output in our tests.

For each engine we report the mean of the six per-prompt median decode rates. Strata divides tokens committed to the
answer, including accepted drafts, by the time from the end of prompt processing to the last token. llama.cpp's
\texttt{eval time} rate divides the tokens generated after the first (including accepted drafts) by the generation
time. Its prompt pass produces the first token. Ratios use the unrounded means, so ratios computed from the rounded
table entries can differ in the last digit. We sample CPU and GPU utilization at 4\,Hz, count NVMe bytes from the
device's \texttt{/sys/block} statistics (the source of \texttt{/proc/diskstats}) and measure memory as the drop in
\texttt{MemAvailable} from before start-up
to its minimum during a run (to just after loading in Table~\ref{tab:p0}). Supplementary Tables~S1 and~S2 give the
per-request decode rates behind Table~\ref{tab:q8} and the ablations in supplementary Table~S9, respectively.

We kept the machine otherwise idle because competing work on the host thread's core slowed decoding. We set aside and
repeated three runs with slow requests and elevated CPU use. Other jobs were recorded during two runs. The cause of
the third remains unknown. The tables report the repeats, and the artifacts retain the original runs.
In a separate test of proactive kernel memory compaction~\cite{linuxcompaction}, changing the setting affected the
\texttt{cudaHostAlloc} variant, while mean decode rates for the main configuration differed by at most 0.1 tokens/s.
We also observed two episodes of much slower decoding that we could not reproduce on demand. In the one episode with
reclaim measurements, kswapd reclaimed pages during the slow requests. The cause remains unknown.
Section~S2 of the supplementary material documents the exclusions, the controlled tests and both episodes.

\subsection{A model that fits: the verification-window fix}
\label{sec:eval-p0}
On the Q2\_0 model, the experts fit in memory, so we can measure the fix from Section~\ref{sec:p0} without serving
expert misses from SSD. Table~\ref{tab:p0} compares Strata 0.1.27 with the fixed engine on six prompts, generating
512 tokens per request with three repeats.

\begin{table*}[t]
\centering
\caption{Strata 0.1.27 and the fixed verification window on the Q2\_0 file (fits in memory). Decode tokens/s (median of
3 repeats, 512 tokens); CPU and GPU utilization while decoding; memory taken by the engine; texts identical to the 0.1.27 full-copy, drafts-off run (of 18).}
\label{tab:p0}
\setlength{\tabcolsep}{4pt}
\begin{tabular}{llcrrrrrrrrrrl}
\toprule
Engine & GPU cache & MTP & mean & code & story & explain & math & essay & tech & CPU\% & GPU\% & GiB & same \\
\midrule
0.1.27 & all 24,576 (copy) & -- & 36.1 & 36.3 & 36.2 & 36.2 & 35.0 & 36.4 & 36.4 & 6 & 95 & 71.0 & 18 \\
0.1.27 & all 24,576 (copy) & \checkmark & 66.1 & 78.9 & 54.9 & 65.4 & 78.3 & 51.7 & 67.6 & 6 & 93 & 71.6 & 18 \\
0.1.27 & 4,096, default split & -- & 25.5 & 25.6 & 26.1 & 24.6 & 23.9 & 27.1 & 25.5 & 100 & 94 & 44.2 & 2$^\dagger$ \\
0.1.27 & 4,096, default split & \checkmark & 35.8 & 39.6 & 33.1 & 34.8 & 37.7 & 33.2 & 36.4 & 100 & 94 & 44.3 & 2$^\dagger$ \\
0.1.27 & 4,096, misses to GPU & -- & 32.0 & 31.8 & 32.3 & 31.4 & 32.3 & 32.5 & 31.8 & 6 & 92 & 44.2 & 2$^\dagger$ \\
0.1.27 & 4,096, misses to GPU & \checkmark & 51.3 & 60.2 & 43.6 & 50.6 & 57.4 & 42.3 & 53.7 & 58 & 92 & 44.3 & 1$^\dagger$ \\
fixed & 4,096 (auto) & -- & 34.8 & 34.9 & 35.0 & 34.7 & 34.4 & 35.0 & 34.8 & 5 & 95 & 44.2 & 18 \\
fixed & 4,096 (auto) & \checkmark & 62.3 & 74.2 & 51.6 & 62.4 & 73.0 & 48.3 & 64.1 & 6 & 94 & 44.3 & 18 \\
fixed & 1,024 & \checkmark & 61.6 & 73.4 & 50.9 & 61.4 & 73.1 & 47.3 & 63.6 & 6 & 94 & 40.1 & 18 \\
fixed & all 24,576 (copy) & \checkmark & 65.8 & 78.5 & 54.3 & 65.3 & 78.2 & 51.4 & 67.2 & 5 & 94 & 71.0 & 18 \\
\bottomrule
\multicolumn{14}{l}{$^\dagger$ repeats of the same prompt also differ from each other.}
\end{tabular}
\end{table*}

With 4,096 cache slots, the fix raises MTP decoding from 35.8 to 62.3 tokens/s (+74\%) over the default split and from
51.3 (+21\%) over 0.1.27 with every miss sent to the GPU, and drafts-off decoding from 25.5 to 34.8 tokens/s. CPU
utilization falls from 100\% to 5--6\%. Against keeping a second copy of every expert in GPU-allocated memory, the fixed
engine is 5.8\% slower with MTP and 3.6\% slower without, and uses 27\,GiB less memory. The fixed engine with every
expert copied runs at 65.8 tokens/s, the same as 0.1.27, so the fix costs the fully cached path nothing. The remaining
gap is the read path: an expert in the cache is read from driver memory, the others from registered host memory,
which Table~\ref{tab:membw} shows is slower. Prompt processing is unaffected at 4,096 slots (97--98\% of the full copy)
but halves at 1,024 slots, because Strata borrows cache slots for its prompt buffers and fewer slots force smaller
chunks.

The fix also changes the output. Before it, the CPU computed whichever experts did not fit the cap, and a CPU and a
GPU compute the same expert with a different order of floating-point additions. Which experts went to the CPU depended
on the cache contents and the window's composition, so the same prompt produced different text from run to run
(1--2 of 18 texts matched the reference). After it, every expert is computed by the same GPU kernel in every
configuration, and all 18 texts of every configuration are identical to the reference, including drafts-off decoding
and the prompts read through verification windows.

\subsection{The 188\,GB model}
\label{sec:eval-q8}
\begin{table*}[t]
\centering
\caption{Decoding the 188\,GB Q8\_0 file on the 128\,GB GB10. Decode tokens/s per prompt (median of 2 repeats, 256
tokens) and their mean; CPU and GPU utilization while decoding; memory taken by the engine; NVMe GB read per request
while reading the prompt / while decoding; same: requests whose generated text is identical to that of our 45\%,
drafts-off run (of 12). DRAM tier shares are of all 24,576 experts and include the 1,024-expert device tier (at 60\%,
1,024 + 13,723 experts). Strata 0.2.6 ran with its conversation cache off. The ratios in the text use the unrounded
means.}
\label{tab:q8}
\setlength{\tabcolsep}{3.2pt}
\begin{tabular}{llcrrrrrrrrrrcc}
\toprule
Engine & Expert memory & MTP & mean & code & story & explain & math & essay & tech & CPU\% & GPU\% & GiB & NVMe GB & same \\
\midrule
this work & DRAM tier 45\% & -- & 16.4 & 16.6 & 17.1 & 16.6 & 14.5 & 16.4 & 16.9 & 7 & 95 & 63.5 & 19.8 / 47.8 & 12 \\
this work & DRAM tier 45\% & \checkmark & 26.0 & 30.9 & 24.6 & 25.6 & 23.6 & 22.3 & 29.2 & 10 & 95 & 64.3 & 20.1 / 54.5 & 12 \\
this work & DRAM tier 60\% & -- & 17.6 & 17.7 & 17.8 & 17.9 & 17.2 & 17.4 & 18.0 & 6 & 95 & 82.9 & 9.3 / 25.7 & 12 \\
this work & DRAM tier 60\% & \checkmark & \textbf{30.0} & 35.9 & 25.8 & 28.6 & 33.2 & 24.1 & 32.2 & 6 & 95 & 81.9 & 9.8 / 28.4 & 12 \\
this work & DRAM tier 75\% & -- & 18.2 & 18.0 & 18.1 & 18.5 & 17.6 & 18.1 & 18.7 & 6 & 94 & 100.1 & 4.7 / 13.6 & 12 \\
this work & DRAM tier 75\% & \checkmark & 31.6 & 37.5 & 27.1 & 29.8 & 36.0 & 25.6 & 33.9 & 6 & 94 & 100.3 & 4.6 / 14.5 & 12 \\
\midrule
Strata 0.2.2 & budget 66.8\,GiB, exact & -- & 5.0 & 6.0 & 5.1 & 6.6 & 4.8 & 3.1 & 4.2 & 78 & 94 & 85.9 & 3.9 / 14.3 & -- \\
Strata 0.2.2 & budget 66.8\,GiB, exact & \checkmark & 4.6 & 5.0 & 4.9 & 6.2 & 5.1 & 2.5 & 3.6 & 58 & 95 & 85.7 & 4.6 / 14.6 & -- \\
\midrule
Strata 0.2.6 & budget 66.8\,GiB, exact & -- & 4.3 & 3.8 & 3.6 & 6.0 & 3.0 & 4.7 & 5.1 & 74 & 93 & 86.2 & 3.7 / 14.3 & -- \\
Strata 0.2.6 & budget 66.8\,GiB, exact & \checkmark & 5.2 & 6.0 & 4.4 & 7.7 & 3.6 & 5.7 & 4.1 & 71 & 94 & 86.2 & 3.7 / 13.1 & -- \\
Strata 0.2.6 & same, unbuffered$^\S$ & -- & 10.2 & 11.1 & 11.7 & 11.1 & 8.2 & 10.0 & 9.1 & 91 & 92 & 85.8 & 18.2 / 72.2 & -- \\
Strata 0.2.6 & same, unbuffered$^\S$ & \checkmark & \textbf{11.6} & 13.6 & 12.6 & 13.6 & 8.8 & 10.0 & 11.1 & 87 & 92 & 86.0 & 15.3 / 87.1 & -- \\
Strata 0.2.6 & budget 90\,GiB, defaults$^\ddagger$ & \checkmark & 19.5 & 21.7 & 17.9 & 17.4 & 20.4 & 15.9 & 23.8 & 90 & 92 & 108.6 & 2.9 / 16.4 & -- \\
\midrule
llama.cpp & all experts on CPU & -- & 5.2 & 5.0 & 5.1 & 5.2 & 5.2 & 5.1 & 5.4 & 35 & 14 & 9.5 & 2.6 / 6.9 & -- \\
llama.cpp & all experts on CPU & \checkmark & 8.8 & 10.2 & 7.4 & 8.6 & 10.0 & 6.7 & 9.9 & 35 & 15 & 14.4 & 3.5 / 9.9 & -- \\
llama.cpp & 20 layers' experts on CPU & -- & 7.7 & 7.7 & 7.4 & 7.7 & 7.7 & 7.4 & 8.1 & 26 & 30 & 79.9 & 3.9 / 9.8 & -- \\
\bottomrule
\multicolumn{15}{p{0.97\textwidth}}{$^\ddagger$ skips a missed expert that every token of a window routes among its 3 lowest-weighted of 10 (\texttt{STRATA\_ROUTE\_TAIL\_SKIP=7}), which changes the output. $^\S$ its unbuffered file tier forced on (\texttt{STRATA\_UNBUFFERED\_LOAD=1}); at 66.8\,GiB its own rule reads through the page cache.}
\end{tabular}

\end{table*}

At 60\% expert residency, our tier decoded the 188\,GB Q8\_0 model at 30.0 tokens/s with MTP and used 82\,GiB
of memory (Table~\ref{tab:q8}). At comparable memory use, the fastest exact Strata 0.2.6 configuration we measured
used unbuffered reads and reached 11.6 tokens/s with MTP at 86\,GiB. Without drafts, our tier decoded at 17.6
tokens/s and this Strata configuration at 10.2 tokens/s. These rates give speedups of 2.6$\times$ with MTP and
1.7$\times$ without drafts.

Changing the share of resident experts shows how the tier trades memory for speed. With MTP, increasing residency
from 45\% (64\,GiB) to 75\% (100\,GiB) raised the mean rate from 26.0 to 31.6 tokens/s. Without drafts the
corresponding rates were 16.4 and 18.2 tokens/s. At 60\% residency, the MTP rate varied from 24.1 to 35.9 tokens/s
across prompts as the number of tokens committed per window varied from 1.7 to 3.3. The six configurations
(45, 60 and 75\% residency, each with and without MTP) produced the same output strings as the 45\%, drafts-off
run for all 12 requests. CPU utilization stayed at 6--10\%, with one host thread polling for work and the GPU
computing every expert.

The engine's read counters help explain these rates. At 60\% residency it read 25.5\,GB per request from the SSD
while decoding without drafts and 28.1\,GB with MTP (Table~\ref{tab:q8} reports the disk's counters). The
corresponding average rates, 1.8 and 3.3\gbs{}, were well below the 9--12\gbs{} the SSD delivers. At this
residency the time spent waiting for individual reads limits decoding. At 45\% residency the tier read almost
twice as much (47.8 and 54.8\,GB per request). Processing the short prompts (34--70 tokens) through verification
windows read a further 9--10\,GB at 60\% residency and took about 1.2\,s because a six-token prompt window
routes to about 35 distinct experts per layer.

\subsection{Where the time goes}
\label{sec:eval-breakdown}
\begin{figure}[t]
\centering
\includegraphics[width=\columnwidth]{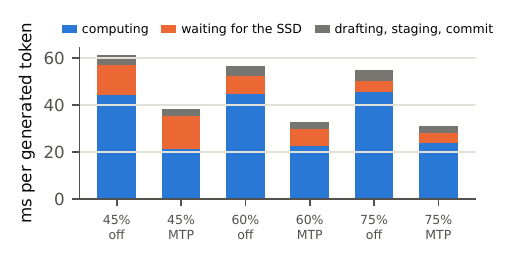}
\caption{Time per generated token in the final runs, from the engine's window timing: the part during which the host
waited for SSD reads, drafting, staging and commit, and the rest (the GPU computing, and the host planning).}
\label{fig:breakdown}
\end{figure}

The engine's per-stage GPU timers show where a window goes (STRATA\_VERIFY\_PROFILE, three prompts). Per drafts-off
token at 45\% residency, the GPU spends 28.4\,ms in the dense projections, 15.0\,ms in the experts, 2.8\,ms in
attention, recurrence and combining, 1.0\,ms waiting for the host's plan, and 12.0\,ms waiting for SSD reads. The dense
projections read 4.79\,GB per window at about 169\gbs, 72\% of what driver-allocated memory delivers; the experts read
2.5\,GB per token at 167\gbs, the rate at which the GPU reads registered memory (Table~\ref{tab:membw}), so the DRAM
tier is read as fast as its memory allows. An MTP window of 2.9 tokens reads the dense weights once (29.3\,ms) and
about twice the experts (29.4\,ms). Figure~\ref{fig:breakdown} shows the final runs: the SSD wait per drafts-off token
falls from 13.0\,ms at 45\% residency to 7.8\,ms at 60\% and 5.0\,ms at 75\%, and at 25\% it was 24--30\,ms in the
preliminary runs.

\paragraph{Performance model}
A trace-driven model calibrated on the Q2\_0 file overlaps each window's SSD reads with its DRAM transfers and charges
the longer of the two; with 165\gbs{} for the DRAM-tier reads (an input of the model; Section~S6 of the supplementary
material compares it with the measured rates) it predicts
20.6--20.9 tokens/s without drafts and 30.7--32.6 with MTP at 45--75\% residency. The measured
rates are 79--87\% of that without drafts and 85, 93 and 97\% with MTP at 45, 60 and 75\%, and the gap is the SSD
wait: subtracting the time the host waited for reads leaves the drafts-off rates within 5\% of the model
(supplementary material, Section~S6 and Figure~S1).

\subsection{Comparison with the baselines}
\label{sec:eval-baselines}
The exact Strata comparison in Section~\ref{sec:eval-q8} uses a 66.8\,GiB RAM budget (about 86\,GiB taken).
At this budget, both Strata 0.2.2 and 0.2.6 select the page cache for experts beyond the budget. With MTP, 0.2.2
reached 4.6 tokens/s and 0.2.6 reached 5.2 tokens/s using that policy. Forcing unbuffered reads on in 0.2.6
gave the faster baseline used in our main comparison. In both releases, the CPU still computes experts missing
from the GPU cache. In the 0.2.2 profiling runs these computations accounted for most of each verification
window, and in 0.2.6 CPU utilization reached 87--91\% even with unbuffered reads. Section~S7 of the supplementary
material gives the timing breakdown and settings.

Increasing Strata's RAM budget or allowing its default approximation changes the comparison. The approximation
skips a missed expert if every token in the window ranks it among the three lowest-weighted of its ten routed experts.
This can change the generated text.
With a 90\,GiB budget (about 109\,GiB taken), 0.2.6 decoded at 15.5 tokens/s with exact settings and
19.5 tokens/s with the approximation, both with MTP. The budget increase accounts for most of the gain over the
66.8\,GiB page-cache runs (supplementary material, Section~S7).

With all experts computed on the CPU (\texttt{--cpu-moe}), llama.cpp reads them from the memory-mapped GGUF and
decodes at 5.2 tokens/s without drafts and 8.8 tokens/s with MTP. Our tier at 60\% residency is 3.4$\times$ as
fast in each comparison. The MTP configurations differ: llama.cpp uses up to three MTP drafts, while Strata can
also use prompt-lookup drafts. For llama.cpp, enabling MTP changed the output from its own drafts-off run.
Keeping the experts of 28 of its 48 layers in GPU memory
(\texttt{--n-cpu-moe 20}) raised llama.cpp's drafts-off rate to 7.7 tokens/s, against our 17.6 tokens/s
(2.3$\times$). We tested this partially GPU-resident configuration only without drafts. Linux counts file pages
in llama.cpp's page cache as available memory, so the memory column of Table~\ref{tab:q8} understates its
footprint. We therefore restrict the memory comparison to Strata. On the short prompts the median time to the first token
was 1.1--1.2\,s with our tier, 6.5--8.8\,s with exact Strata 0.2.2 and 8--12\,s with llama.cpp.

\paragraph{Prompt processing}
With the tier at 60\% residency, the 5.4K-token prompt is read at 633 tokens/s and the 18.9K-token prompt at
848 tokens/s, in 8,192-token chunks that bypass the DRAM tier; llama.cpp reads the same 5.4K-token document at 2.8
tokens/s with its default operator offload, and Strata 0.2.2 in its exact RAM-budget mode at 200 tokens/s, so on that
prompt our tier is 3.2$\times$ as fast as the faster of the two prefill baselines we measured (we did not measure
0.2.6's prompt processing; supplementary material, Section~S6).

\subsection{Ablations}
\label{sec:ablation}
We separated the two ways the tier hides SSD latency by testing three configurations at 60\% residency.
With MTP and both mechanisms disabled, the engine decoded at 24.1 tokens/s. The GPU waited for a layer's reads
before computing the resident experts. Overlapping those reads with the resident experts' computation raised the rate to 27.9 tokens/s.
Adding next-layer prefetch raised it to 30.0 tokens/s. Without drafts, the same three configurations decoded
at 15.9, 16.6 and 17.6 tokens/s. We tested next-layer prefetch only with within-layer overlap enabled.

Prefetch helped even though it increased the volume read from the SSD. With MTP, starting reads one layer early
increased traffic from 19.2 to 28.1\,GB per request but reduced the host's wait for SSD reads from 11.6 to
7.1\,ms per generated token. This trade-off depended on residency. At 45--60\%, where misses were infrequent
and latency-bound, prefetch improved decoding by 4--9\% in the residency sweep. At 25\% with MTP, the SSD was
near its bandwidth limit and unused reads offset the benefit. Section~S4 of the supplementary material
(Tables~S8 and~S9) gives the full results, including wider and deeper predictions, the I/O thread count, and
the memory used for the host slots.

\subsection{Quality and exactness}
\label{sec:quality}
We checked whether changing expert placement or enabling MTP changed the generated text at a fixed quantization.
Q2\_0 fits on this machine, so we could compare against a run with all experts resident. With 54\% and 32\%
resident, the engine read up to 21\,GB per request from the SSD and produced the same text as the fully resident
run on all three prompts (256 tokens each, one run per prompt). For Q8\_0 the reference was the 45\%, drafts-off
run. Across the six prompts tested twice, all six tier configurations matched that reference
(Table~\ref{tab:q8}). The agreement tests compared generated strings. We did not compare token ids or logits
across tier configurations. Our cross-engine check covered one code prompt on the same Q8\_0 weights. Our
engine's greedy output matched llama.cpp's over the 128 generated tokens.

A separate comparison measures the effect of quantization on the model itself. With llama.cpp's perplexity tool
on wikitext-2 (8 chunks of 2,048 tokens), Q8\_0 reached a perplexity of 1.975$\pm$0.036 and Q2\_0
2.634$\pm$0.057 (+33\%). Relative to Q8\_0, Q2\_0 had a mean KL divergence of 0.463 (median 0.055) and agreed
on the top-1 token 81.7\% of the time.

\section{Routing Locality}
\label{sec:locality}

Next-layer prefetch predicts which experts to read early. Cache replacement decides which expert to evict
so that a future token can find what it needs in DRAM. We compared replacement policies by replaying the
routing decisions of Qwen3.8-Flash-Next (Q2\_0) on the six decode prompts and two long prompts
(5,986 token positions), recorded with and without MTP. With room for 8,192 of the 24,576 experts,
LRU missed on 8.7\% of accesses. Neither ARC nor LRU-2 improved on it. Belady's optimal policy missed on
4.0\%, but giving LRU exact knowledge of the next 16 tokens reduced its miss rate only to 7.7\%.
We therefore kept LRU and focused on hiding the latency of the remaining misses.

To see how far eviction decisions need to look ahead in other models, we replayed llama.cpp routing traces
from Qwen3.8-Flash-Next and five other MoE models on a 157K-token mix shared by the six models (supplementary material,
Section~S5, Tables~S10 and~S11). For caches holding 10--50\% of the (layer, expert) pairs, LRU missed
1.5--2.7$\times$ as often as Belady's MIN, which can bypass the cache. To evaluate lookahead alone, we compared
policies that admit every requested expert. With a cache holding 25\% of the pairs, knowing the next 16 tokens
closed about 100\% of the gap in miss rate between LRU and optimal replacement without bypass for Mixtral-8x7B
and gpt-oss-20b, but only 32\% for Qwen3.8-Flash-Next. The latter would need a longer forecast to approach
the optimum, of the kind SeqMoE uses for eviction~\cite{seqmoe}.

\section{Limitations and Future Work}
\label{sec:limitations}

\paragraph{Scope}
We measured end-to-end decoding on one model family and one machine. The design depends on properties the GB10 shares with other
unified-memory machines (one DRAM, a GPU that reads host memory in place, an NVMe SSD), but the read-path gap of
Table~\ref{tab:membw} and the CPU's inability to add bandwidth are GB10 measurements, and AMD's and Apple's machines
may differ. All runs decode one request at a time at temperature 0; batched serving and sampling were not evaluated.

\paragraph{The remaining SSD time}
At 45\% residency, next-layer prefetch predicted about half of the actual misses (supplementary material,
Section~S4, \emph{Next-layer prediction}). Where latency limits decoding, predicting more misses early enough
for their reads to finish could reduce the wait. A sequence model of routing~\cite{seqmoe} could guide
these reads without changing the output. A trained prerouter that replaces the router~\cite{edge0} can change it.
At 25\% residency with MTP, SSD bandwidth limits decoding. Here a better replacement policy could reduce
the number of reads, although the replays in Section~\ref{sec:locality} do not quantify a speed gain.
A more compact representation for rarely used experts could reduce the bytes per miss at the cost of changing the output.

\paragraph{Compute efficiency}
At 75\% residency the SSD is no longer the bound: the GPU's own work is, and its dense projections read memory at
72\% of the rate of driver-allocated memory (Section~\ref{sec:eval-breakdown}). Strata's
kernels for this model were written for discrete GPUs with tens of megabytes of L2 cache; tuning them for the GB10 is
orthogonal to this paper.

\paragraph{Memory reclaim}
Twice, decoding slowed by an order of magnitude; in the episode we sampled, kswapd was reclaiming memory during the slow
requests (Section~\ref{sec:eval}). We did not find the cause and stopped looking. Measurements on this machine should check that kswapd is idle before measuring and once
the engine has loaded, and set aside runs during which it reclaims; the artifacts include that check, a sampler of the
kernel's reclaim counters, and the slow runs' logs.

\paragraph{Strata's evolution}
We built on Strata 0.1.27 and compared against releases 0.2.2 and 0.2.6, the newest when we measured (released
2026-10-25, measured 2026-10-26).
The SSD tier that release 0.2.4 added belongs to a separate engine for DeepSeek-V4.1-Flash, which at that release was
built only for x86-64 PCs and so could not run our model on our machine; release 0.2.7.1 (2026-10-28) brought both
engines to the DGX Spark, and a pull request of 2026-11-07, closed without being merged on 2026-11-19, proposed to let
that engine's GPU read a registered RAM store in place while the CPU still computes the
misses~\cite{strata027,strata5453}. We did not measure
these later releases, and our ratios against 0.2.6 should not be carried over to them; comparing the two designs on
one model would mean porting one of them into the other engine. Strata's releases also
add features we did not port (tail skipping of missed experts, which changes the output; a NUMA-aware CPU pool; new
quantization formats). The verification-window limit of Section~\ref{sec:p0} is still present in 0.2.6, and our
changes could be contributed upstream.

\paragraph{Exactness across engines}
On Q2\_0 our generated text matched the fully resident run of the same engine for the three prompts tested. Q8\_0 does not fit in this
machine's DRAM, so we compared all six tier configurations against the 45\%-resident, drafts-off run
(Section~\ref{sec:quality}). Their generated strings matched on all six prompts run twice. Across engines,
we checked one code prompt and obtained the same text as llama.cpp over the 128 tokens generated on Q8\_0.
We did not test cross-engine agreement on other prompts or compare token IDs or logits in these generation checks.

\section{Conclusion}
\label{sec:conclusion}

On the GB10, duplicating a cached expert consumes space in the same DRAM, and computing experts on the CPU
competes with the GPU for bandwidth. Our tier keeps one resident copy of each cached expert in shared DRAM
for the GPU to read in place. It reads missing experts directly from NVMe into registered slots while the
GPU computes the resident experts, and uses next-layer prediction to start reads earlier. Across six prompts
run twice, all six tier configurations produced the same text as the 45\%-resident, drafts-off run.
With 60\% of the experts resident and MTP enabled, the tier ran the 188\,GB Q8\_0 model on a 128\,GB
DGX Spark at 30.0 tokens/s using 82\,GiB. The fastest exact Strata 0.2.6 configuration we measured
at comparable memory use reached 11.6 tokens/s with MTP and used 86\,GiB; without drafts the two decoded at 17.6 and
10.2 tokens/s. llama.cpp computing every expert on the CPU decoded at 8.8 tokens/s with its own MTP drafts and 5.2
without, so the tier is 3.4$\times$ as fast in each comparison. A latent limit in the speculative verification window
of the engine we built on had kept a model that fits in memory at 57\% of its speed (35.8 against 62.3 tokens/s);
removing it was a 30-line change.

\section*{Artifact Availability}
\label{sec:artifacts}
The modified engine (patches against Strata 0.1.27 and the build changes for Strata 0.2.2 and 0.2.6 on Arm), the
benchmark harness and microbenchmarks, the analysis scripts, and the per-run logs and summaries of every run in the
paper and the supplementary material, the runs set aside included (each run's command line, its engine or server
logs as applicable, request texts and resource samples), are available at \url{https://github.com/dsc-chiba-u/uma-moe} and archived at \url{https://doi.org/10.5281/zenodo.24486237};
the routing traces of the Q2\_0 runs, the locality traces of the six models and the perplexity logits are deposited
there as a separate dataset record (\url{https://doi.org/10.5281/zenodo.24517462}). The models are the public GGUF files of Unsloth and
ISTA-DASLab~\cite{unslothq8,gsqrco}; the artifacts list the sources of the models in the locality study.

\section*{Acknowledgments}
This work was carried out with substantial use of an AI system. Claude (Anthropic), used through the Claude Code agent
with the Claude Opus 5.5 model (and the Claude Fable 5.1 model for the revision after review), wrote the changes to the Strata engine and the benchmark and analysis code
(Sections~\ref{sec:design} and~\ref{sec:impl} and the released artifacts), ran the experiments, analyzed the results
and produced every table and figure (Sections~\ref{sec:background}, \ref{sec:char}, \ref{sec:design}
and~\ref{sec:eval}--\ref{sec:locality}, and the supplementary material), checked the
references against the publishers' records, wrote the automated check of the paper's numbers against the raw data, and
drafted the text of all sections. The human authors defined the research objectives, directed the investigation, and
take full responsibility for the accuracy, originality, experimental validity, and conclusions of this work.
Claude checked the paper's numbers, code and references against the raw data and the primary sources. A second AI
agent, ChatGPT (OpenAI) with the Astra 6.2 model, independently checked the manuscript and selected results before
submission, as the research validation record documents. The authors reviewed the manuscript, the source code, the experimental records and the references
to the extent that record documents.
H. Nishiuchi is the representative director of SoujouData Inc.; the company had no role in this work.
This work was supported by JSPS Program for Forming Japan's Peak Research Universities (J-PEAKS) Grant Number
JPJS00420230002.

\bibliographystyle{IEEEtran}
\bibliography{refs}

\end{document}